\documentclass[pdflatex,referee,sn-nature]{sn-jnl}

\usepackage[justification=justified, font=small]{caption}
\usepackage{graphicx} 
\usepackage{svg} 
\usepackage{amsmath}
\usepackage{subcaption}
\usepackage{xr-hyper} 
\usepackage{hyperref} 
\usepackage[percent]{overpic}

\usepackage{tikz}
\usepackage{subcaption}

\makeatletter
\newcommand*{\addFileDependency}[1]{
  \typeout{(#1)}
  \@addtofilelist{#1}
  \IfFileExists{#1}{}{\typeout{No file #1.}}
}
\makeatother

\hypersetup{
    colorlinks=true,
    linkcolor=blue,
    filecolor=blue,      
    urlcolor=blue,
    citecolor=blue,
    pdftitle={maintext}
    }

\newcommand{\reb}[1]{{\color{blue} #1}}

\newcommand{\meths}[0]{\hyperref[Methods]{Methods}}

\title{\textbf{Passive graphene-based homodyne receiver with simultaneous frequency downconversion and phase demodulation for 6G links}}

\date{\today}

\author[1]{\fnm{Amgalan} \sur{Sodnomai}}

\author[2]{\fnm{Karuppasamy Pandian} \sur{Soundarapandian}}
\equalcont{These authors contributed equally to this work.}

\author[3]{\fnm{Ronny} \sur{de la Bastida}}
\equalcont{These authors contributed equally to this work.}

\author[3]{\fnm{Enzo} \sur{Rongione}}

\author[3]{\fnm{Anand} \sur{Nivedan}}

\author[4]{\fnm{Kenji} \sur{Watanabe}}

\author[5]{\fnm{Takashi} \sur{Taniguchi}}

\author[2,6]{\fnm{Frank~H.~L.} \sur{Koppens}}

\author[1]{\fnm{Idelfonso} \sur{Tafur Monroy}}

\author*[2]{\fnm{Sebastián} \sur{Castilla}}\email{sebastian.castilla@icfo.eu}

\author*[3,7]{\fnm{Klaas-Jan} \sur{Tielrooij}}\email{k.j.tielrooij@tue.nl}

\author*[1]{\fnm{Bruno} \sur{Cimoli}}\email{b.cimoli@tue.nl}

\affil[1]{\orgdiv{Department of Electrical Engineering}, \orgname{TU Eindhoven}, \orgaddress{\street{Groene Loper 19}, \city{Eindhoven}, \postcode{5612 AP}, \country{Netherlands}}}

\affil[2]{\orgname{ICFO - Institut de Ciències Fotòniques, The Barcelona Institute of Science and Technology}, \postcode{08860}, \state{Castelldefels (Barcelona)}, \country{Spain}}

\affil[3]{\orgname{Catalan Institute of Nanoscience and Nanotechnology (ICN2), CSIC and BIST}, \orgaddress{\street{Campus UAB, Bellaterra}, \postcode{08193}, \state{Barcelona}, \country{Spain}}}

\affil[4]{\orgdiv{Research Center for Electronic and Optical Materials}, \orgname{National Institute for Materials Science}, \orgaddress{\street{1-1 Namiki}, \city{Tsukuba}, \postcode{305-0044}, \country{Japan}}}

\affil[5]{Research Center for Materials Nanoarchitectonics, National Institute for Materials Science, 1-1 Namiki, Tsukuba, 305-0044, Japan}

\affil[6]{\orgname{ICREA - Institució Catalana de Recerca i Estudis Avançats}, \postcode{08010}, \state{Barcelona}, \country{Spain}}

\affil[7]{\orgdiv{Department of Applied Physics}, \orgname{TU Eindhoven}, \orgaddress{\street{Den Dolech 2}, \city{Eindhoven}, \postcode{5612 AZ}, \country{Netherlands}}}

\abstract{
\textbf{The sixth-generation (6G) of wireless networks will deliver unprecedented data rates, energy efficiency, and spectral agility, particularly in the sub-terahertz spectrum. Phase modulation formats such as differential binary phase-shift keying (DBPSK) are essential to meet these requirements, yet their implementation is hindered by the complexity of conventional receiver schemes with high power consumption due to the use of local oscillators and complex signal processing. Here, we report a passive graphene-based homodyne receiver capable of simultaneous frequency downconversion and phase demodulation without the need for a local oscillator, bias voltage, or digital processing. Our receiver integrates a novel graphene detector-interferometer into a DBPSK receiver scheme, performing direct demodulation of wireless signals into baseband non-return-to-zero (NRZ) format. Experimental validation using a radio-over-fiber transmitter demonstrates successful DBPSK demodulation at the W-band (75-110 GHz) at data rates up to 2.5 Gbps with bit error rate below $10^{-5}$ measured in real time. Experimental results confirm the receiver’s functionality and highlight its potential for low-power, high-speed wireless communication. This proof-of-concept paves the way for compact, energy-efficient coherent receivers for future 6G networks and beyond.}
}

\begin{document}

\maketitle

\section*{Introduction}
The upcoming sixth generation of mobile networks (6G) aims to enhance the current 5G by improving capacity, latency, reliability, coverage, and energy efficiency while introducing new technologies~\cite{6G_survey_2024}. One key advancement in 6G is the use of millimeter-waves and sub-terahertz (sub-THz) frequency bands, which offer significantly broader bandwidth compared to the overcrowded sub-6 gigahertz (GHz) frequency range~\cite{Ericsson_6G_THz}. While 5G introduced the frequency range called FR2, which supports mm-wave bands up to 71 GHz, 6G aims to extend the used spectrum to the 100-300 GHz band to reach terabit data transmission rates~\cite{Song_THzCommunications}. The W-band (75-110 GHz) is a balanced compromise between enabling multi-gigabit per second (Gbps) data rates and low atmospheric attenuation, as demonstrated by multiple field experiments that achieved transmission distances of the order of kilometers~\cite{Zhu:22, Wband_30km}. \\

To meet the 6G goal of providing network data rates of 10 Gbps per user and 1 terabit per second (Tbps) total throughput~\cite{6G_survey_2024}, advanced modulation techniques are required. In particular, phase modulation formats such as Phase Shift Keying (PSK) and Quadrature Amplitude Modulation (QAM) are essential due to their superiority over amplitude-based schemes in terms of spectral efficiency and robustness to noise and channel impairments.~\cite{W-band_multiCAP}. However, phase modulation requires complex coherent detection schemes and signal processing, leading to increased complexity and power consumption, particularly in analog-to-digital (ADCs) and digital-to-analog (DACs) converters whose power consumption scales exponentially with the number of resolution bits~\cite{Song_THzCommunications}. This problem is the main bottleneck of wireless broadband links and particularly affects phase modulation formats that rely on coherent detection and advanced signal processing~\cite{DSP_challenges}. \\

Graphene has the potential to address these challenges in future 6G networks \cite{Montanaro2023,Sorgi2025, Blatter2025,Santana2025, Elumalai2026}, because it has emerged as a promising powerful platform for terahertz detection by exploiting the photo-thermoelectric effect~\cite{vicarelli_graphene_2012,castilla_fast_2019,viti_hbn-encapsulated_2020, Castilla2024, Vangelidis2022, Viti2025, Koepfli2024, Ludwig2024, Viti2025_advanced, Mylnikov2024, Titova2025, defazio2026}. Successful data transmission experiments have reported promising performance of the graphene-based sub-THz detector, in particular Ref.~\cite{soundarapandian_high-speed_2026}, where amplitude modulation was employed. Graphene-based coherent detection has also been demonstrated in~\cite{Lara-Avila2019}; however this approach required a local oscillator in a heterodyne scheme. More recently, a passive phase-sensitive coherent detection was demonstrated in~\cite{de_la_bastida_graphene-enabled_2025} eliminating the need to mix a signal with a local oscillator by integrating a photo-thermoelectric graphene detector with a dipole antenna and a sub-THz cavity. However, coherent data transmission based on a local-oscillator-free graphene-based receiver has not yet been demonstrated.



\begin{figure}[h]
\centering
\includegraphics[width = \textwidth]{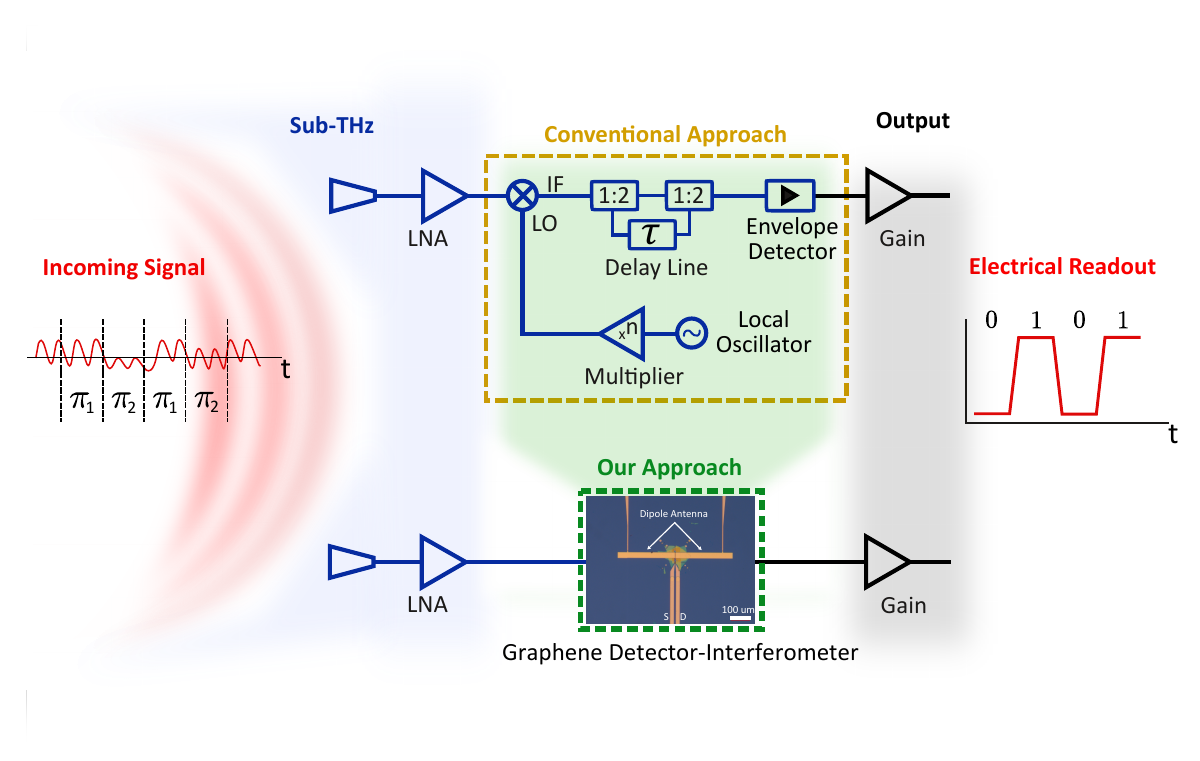}
\caption{\textbf{Comparision of Conventional and proposed Graphene-based phase-sensitive detection approaches.} The conventional DBPSK receiver and the proposed DBPSK receiver based on a graphene detector-interferometer. $\pi_1$ and $\pi_2$ represent two different phase states of the signal. LNA: low noise amplifier, RF: radio frequency, IF: intermediate frequency, LO: local oscillator, 1:2: signal combiner/divider.}
\label{DBPSK_schematics}
\end{figure}

Here, we demonstrate a novel W-band receiver based on the compact and passive integrated graphene detector-interferometer of Ref.~\cite{de_la_bastida_graphene-enabled_2025}, which can simultaneously perform frequency downconversion and phase demodulation without any local oscillator, bias voltage and signal processing. To enhance the incoming signal, dedicated front-end and back-end circuitry are employed, enabling efficient DBPSK demodulation. This drastically simplifies the receiver architecture and reduces power consumption, compared to conventional non-graphene-based approaches. Figure~\ref{DBPSK_schematics} shows the comparison between our proposed graphene-based receiver and a conventional asynchronous DBPSK receiver that consists of a mixer for frequency downconversion from the carrier frequency $f_c$ to an intermediate frequency (IF), one symbol delay line $\tau$, and an envelope detector. We demonstrate that our graphene-based receiver can perform all these functions within a single, compact and passive device. Our experimental results demonstrate wireless DBPSK transmission at a data rate of 2.5~Gbps over a distance of 760~mm, achieving a bit error rate (BER) of $10^{-5}$.

\section*{Results}

\subsection*{A receiver sensitive to the incoming transmitter phase}



\begin{figure}[htbp]
\centering 
\begin{subfigure}[b]{0.48\textwidth}
    \centering
    \begin{tikzpicture}
        \node[anchor=south west, inner sep=0] (img1)
        {\includegraphics[width=\linewidth]{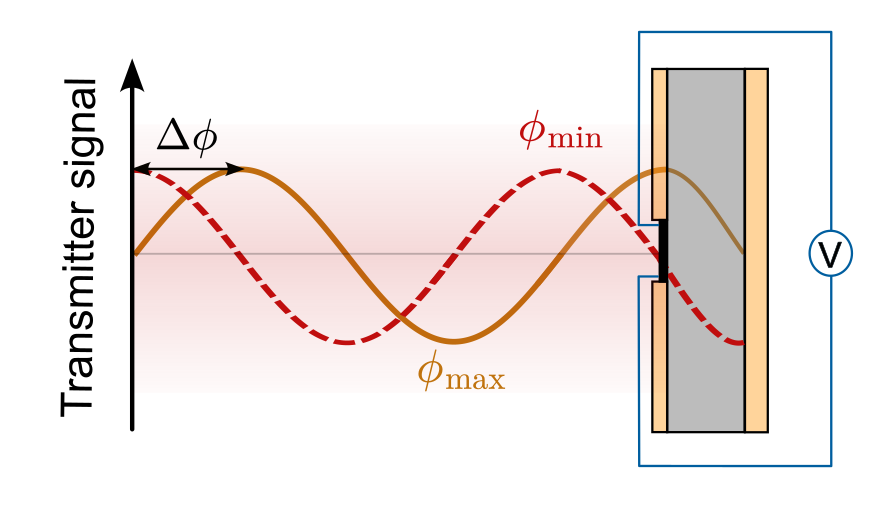}};
        \node[anchor=north west, font=\bfseries, fill=none, inner sep=2pt]
        at ([xshift=5pt,yshift=10pt]img1.north west) {\textbf{a}};
    \end{tikzpicture}
    \label{fig:PhasePic}
\end{subfigure}
\hfill
\begin{subfigure}[b]{0.48\textwidth}
    \centering
    \begin{tikzpicture}
        \node[anchor=south west, inner sep=0] (img2)
        {\includegraphics[width=\linewidth]{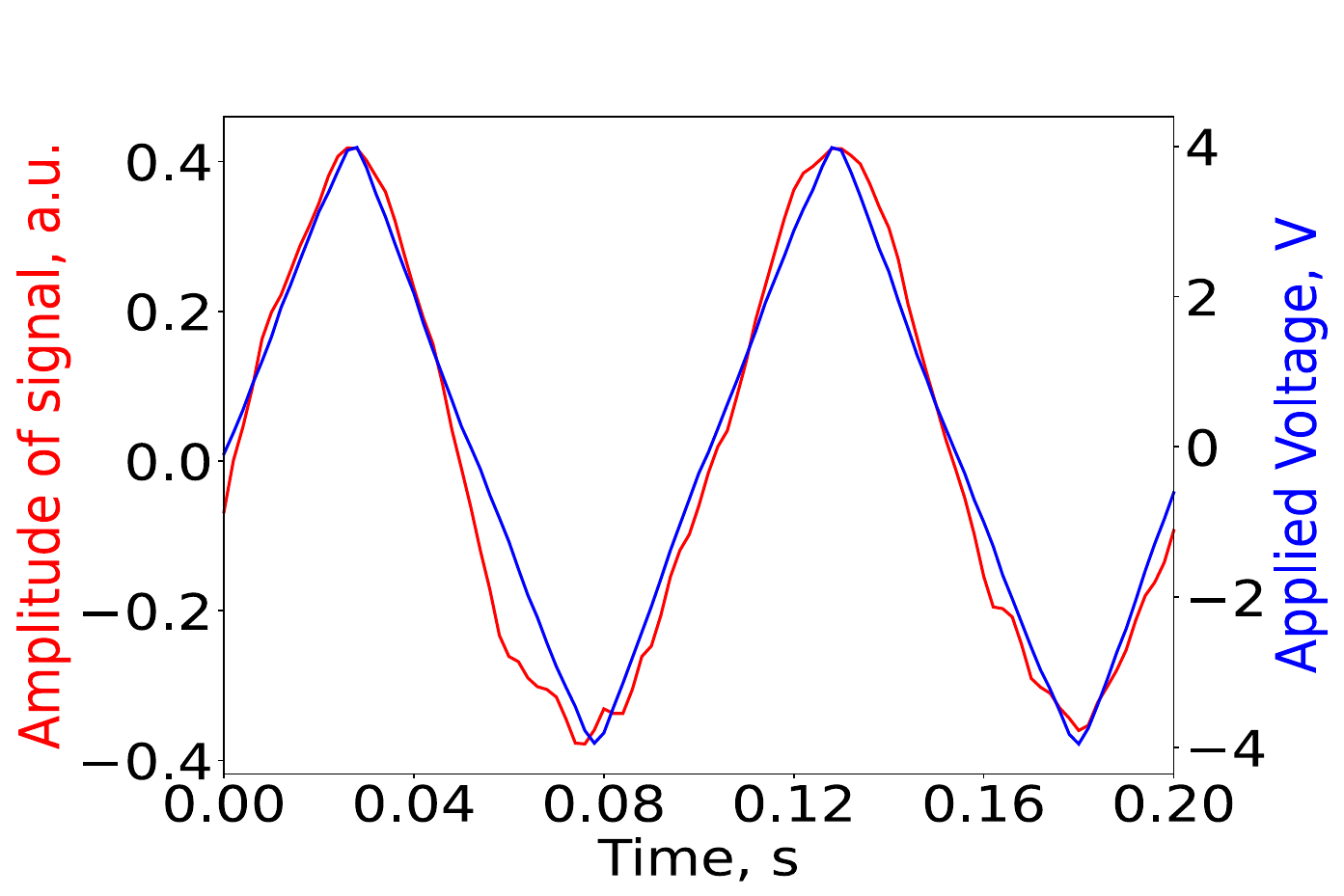}};
        \node[anchor=north west, font=\bfseries, fill=none, inner sep=2pt]
        at ([xshift=5pt,yshift=-5pt]img2.north west) {\textbf{b}};
    \end{tikzpicture}
    \label{fig:TimePhase}
\end{subfigure}

\caption{\textbf{Phase-sensitive detection in graphene-based receiver.} \textbf{(a)} Scheme of the interferences occurring while changing the transmitter phase $\Delta \phi$. \textbf{(b)} Applied voltage to the phase modulator (blue line) and received signal from the graphene receiver (red line).}
\label{fig:MeasRes}
\end{figure}

Our detector consists of an antenna-coupled single-layer graphene on a $\mathrm{Si\text{-}SiO_2}$ substrate with a back mirror. This configuration allows the detector to simultaneously act as an interferometer~\cite{de_la_bastida_graphene-enabled_2025}, enabling phase-sensitive operation as shown in Fig. \ref{fig:MeasRes}\reb{a}. This results in a direct modulation of the photocurrent depending on the phase of the incoming signal. 
 To demonstrate the phase sensitivity of the receiver in a direct way, we change the phase of our W-band transmitter using a phase modulator (PM, see~\meths) as reported in Fig.~\ref{fig:MeasRes}\reb{b}. We clearly observe an effective modulation of the receiver response, closely following the transmitter phase modulation $\phi$ from the phase modulator (set here from $-\pi$ to $\pi$) at a frequency of 10 Hz. Additional characterization of the phase sensitivity of our detector-interferometer can be found as a function of the transmitter distance from the detector (Suppl.~Info.~S2) and as a function of the transmitter frequency (Suppl.~Info.~S3).




\subsection*{Graphene receiver perfomance and DBPSK demodulation}

\begin{figure}[!htbp]
  \centering
  \begin{subfigure}[b]{\linewidth}
    \centering
    \begin{tikzpicture}
      \node[anchor=south west, inner sep=0] (img1)
      {\includegraphics[scale=0.8]{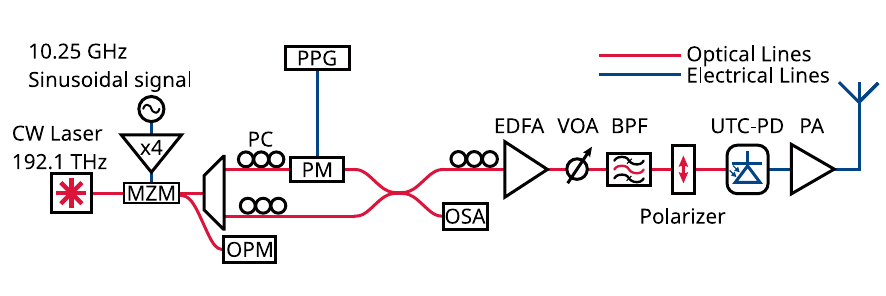}};
      \node[anchor=north west, font=\bfseries, fill=none, inner sep=2pt]
      at ([xshift=5pt,yshift=0pt]img1.north west) {\textbf{a}};
    \end{tikzpicture}
    \label{fig:TxScheme}
  \end{subfigure}
  
  \vskip 0.5em
  
  \begin{subfigure}[b]{\linewidth}
    \centering
    \begin{tikzpicture}
      \node[anchor=south west, inner sep=0] (img2)
      {\includegraphics[scale=0.8]{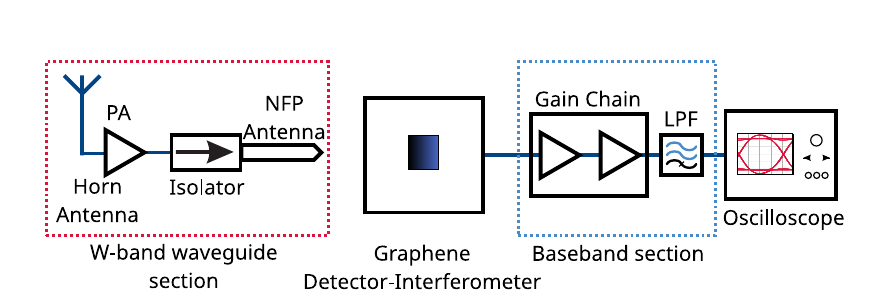}};
      \node[anchor=north west, font=\bfseries, fill=none, inner sep=2pt]
      at ([xshift=5pt,yshift=-5pt]img2.north west) {{b}};
    \end{tikzpicture}
    \label{fig:GrapheneRxScheme}
  \end{subfigure}
  
  \vskip 0.5em
  
  \begin{subfigure}[b]{\linewidth}
    \centering
    \begin{tikzpicture}
      \node[anchor=south west, inner sep=0] (img3)
      {\includegraphics[scale=1, width=0.7\linewidth]{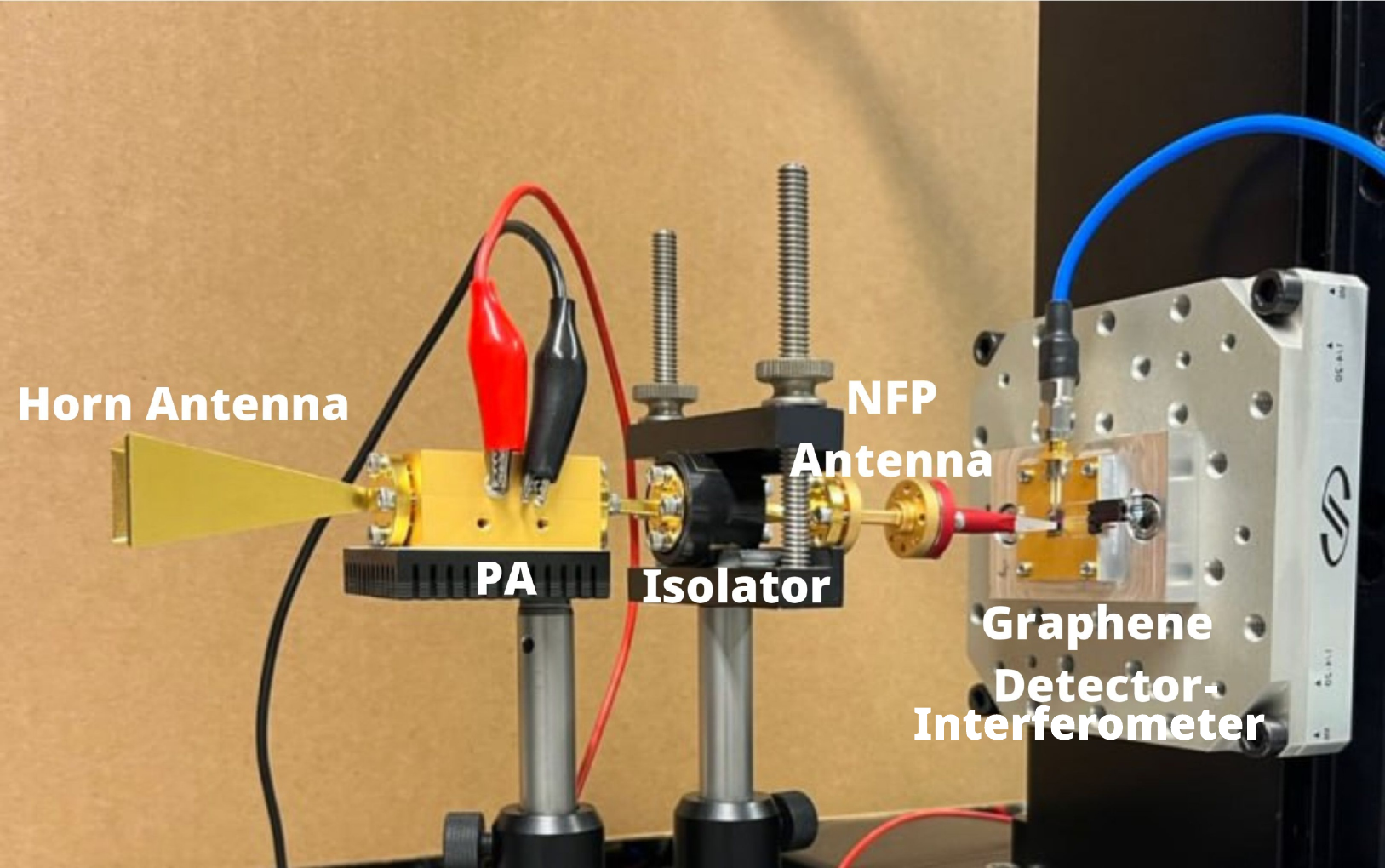}};
      \node[anchor=north west, font=\bfseries, fill=none, inner sep=2pt]
      at ([xshift=5pt,yshift=-5pt]img3.north west) {\textbf{c}};
    \end{tikzpicture}
    \label{fig:Photo}
  \end{subfigure}

  \caption{\textbf{Experimental implementation of the graphene receiver for phase demodulation.} \textbf{(a)} Schematic of radio-over-fiber (RoF) link and W-band transmitter. \textbf{(b)} Schematic of the proposed receiver based on graphene detector. \textbf{(c)} A mirrored photograph of the experimental proposed receiver. CW: Continuous Wave, MZM: Mach-Zehnder Modulator, OPM: Optical Power Meter, PC: Polarization Controller, PM: Phase Modulator, PPG: Pulse Pattern Generator, OSA: Optical Spectrum Analyser, EDFA: Erbium-Doped Fiber Amplifier, VOA: Variable Optical Attenuator, BPF: Band-Pass Filter, UTC-PD: Uni-traveling-Carrier Photodiode, PA: Power Amplifier, NFP: Near-Field Probe, LPF: Low-Pass Filter.}
  \label{fig:vertical}
\end{figure}

Having demonstrated the phase sensitivity of the graphene detector-interferometer, we now demonstrate its integration into a receiver for DBPSK demodulation to perform phase-encoded data transfer. In order to benchmark the capabilities of our proposed receiver, we employ the experimental setup shown in Fig.~\ref{fig:vertical} and described in detail in the~\meths. The distance between the transmitter and the receiver is 760 mm, which guarantees far-field conditions of the antennas. The transmitter is based on a radio-over-fiber link, where a photonic signal is downconverted to the W-band by optical heterodyne detection~\cite{blueSPACE2020} as shown in Fig.~\ref{fig:vertical}\reb{a}. We use the phase modulator for modulating a baseband NRZ signal into a DBPSK signal over a laser carrier frequency. The schematic of the proposed graphene receiver is shown in Fig.~\ref{fig:vertical}\reb{b}. We distinguish three sections: the W-band waveguide section, the graphene detector-interferometer, and the baseband section. The W-band waveguide section includes a horn antenna, a power amplifier (PA) to compensate for losses in the wireless channel and a Near-Field Probe (NFP) antenna in order to guide the mm-wave signal after amplification to the graphene detector as shown in Fig.~\ref{fig:vertical}\reb{c}. The baseband section includes a gain chain of cascaded amplifiers and a low-pass filter (LPF) to remove the out-of-band noise (see~\meths). \\

\begin{figure}[!htbp]
    \centering
    \begin{tabular}{cc}
        \begin{subfigure}[b]{0.48\textwidth}
            \centering
            \begin{tikzpicture}
                \node[anchor=south west, inner sep=0] (img1)
                {\includegraphics[width=\linewidth]{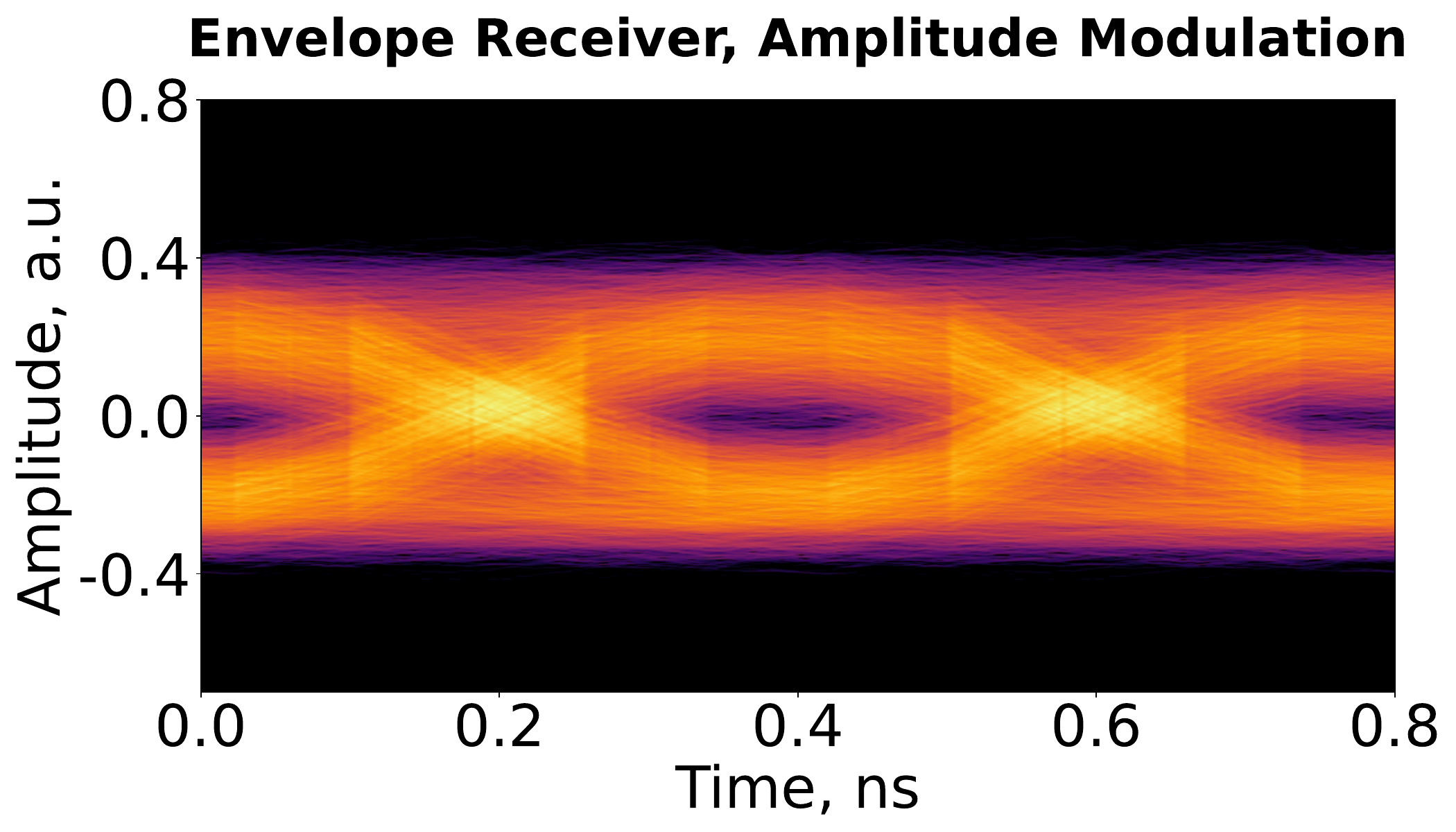}};
                \node[anchor=north west, font=\bfseries, fill=none, inner sep=2pt]
                at ([xshift=5pt,yshift=5pt]img1.north west) {\textbf{a}};
            \end{tikzpicture}
            \label{fig:EyeED_AM}
        \end{subfigure}
        &
        \begin{subfigure}[b]{0.48\textwidth}
            \centering
            \begin{tikzpicture}
                \node[anchor=south west, inner sep=0] (img2)
                {\includegraphics[width=\linewidth]{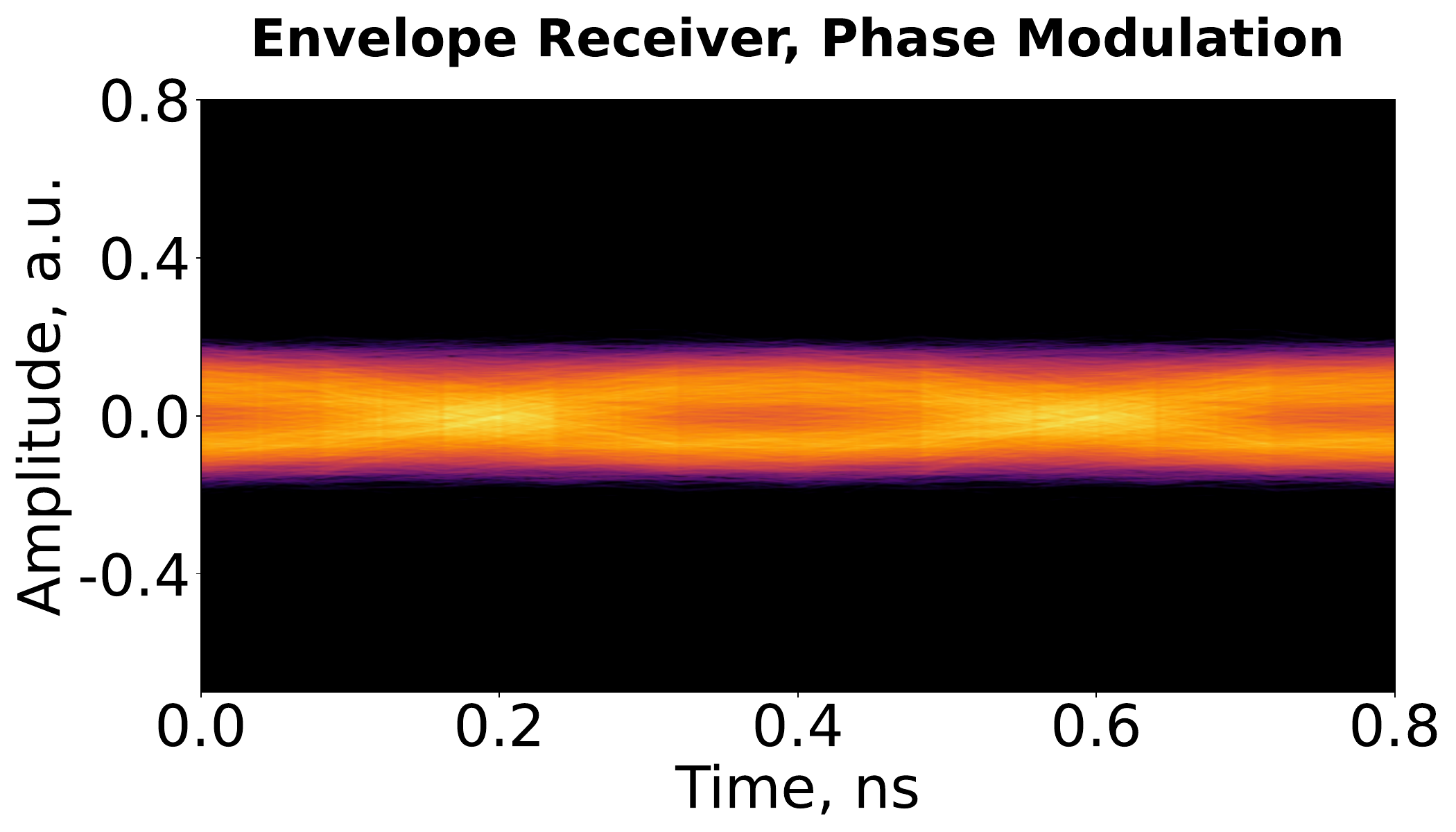}};
                \node[anchor=north west, font=\bfseries, fill=none, inner sep=2pt]
                at ([xshift=5pt,yshift=5pt]img2.north west) {\textbf{b}};
            \end{tikzpicture}
            \label{fig:EyeED}
        \end{subfigure}
        \\
        \begin{subfigure}[b]{0.48\textwidth}
            \centering
            \begin{tikzpicture}
                \node[anchor=south west, inner sep=0] (img3)
                {\includegraphics[width=\linewidth]{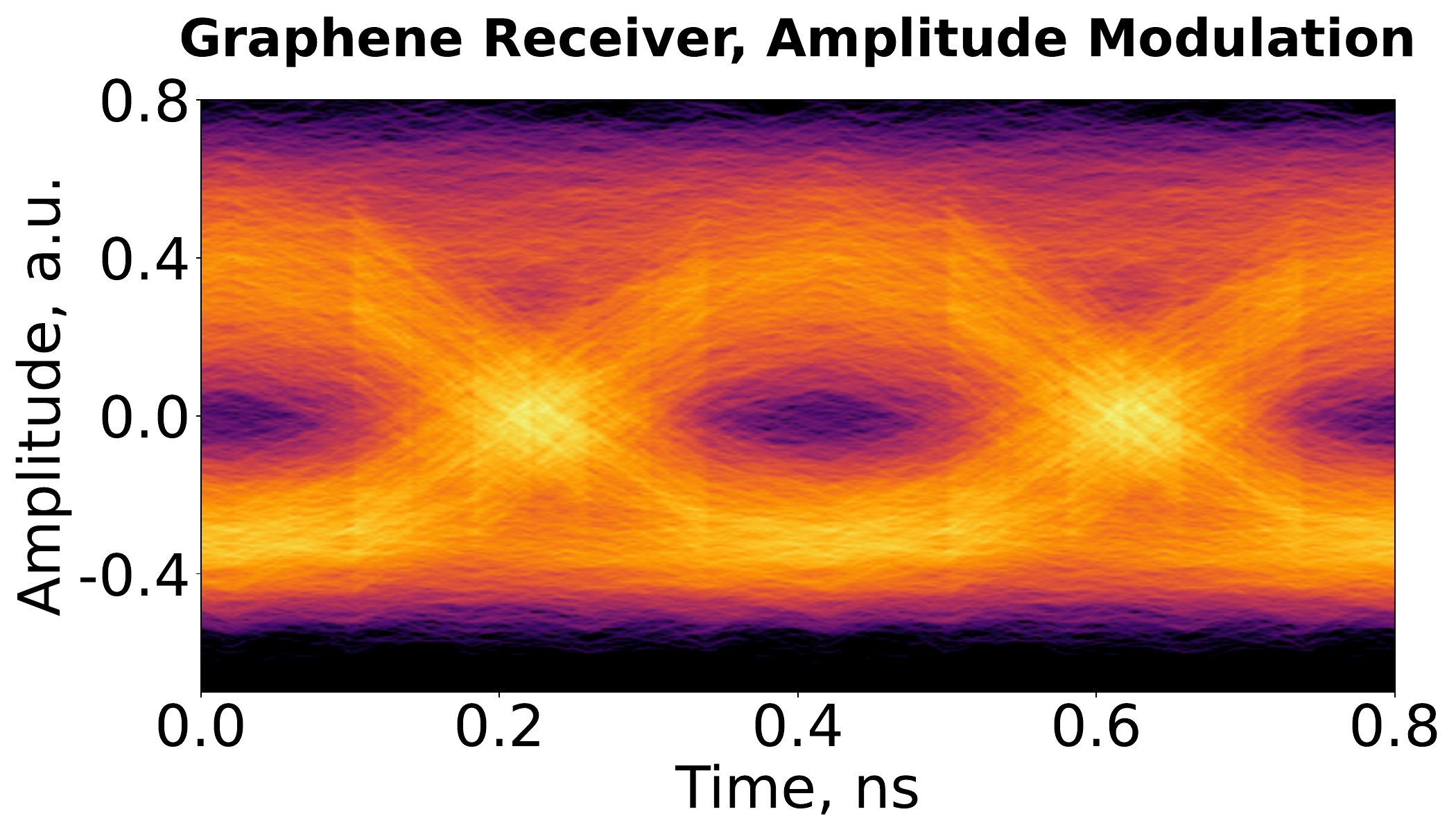}};
                \node[anchor=north west, font=\bfseries, fill=none, inner sep=2pt]
                at ([xshift=5pt,yshift=5pt]img3.north west) {\textbf{c}};
            \end{tikzpicture}
            \label{fig:EyeGD_AM}
        \end{subfigure}
        &
        \begin{subfigure}[b]{0.48\textwidth}
            \centering
            \begin{tikzpicture}
                \node[anchor=south west, inner sep=0] (img4)
                {\includegraphics[width=\linewidth]{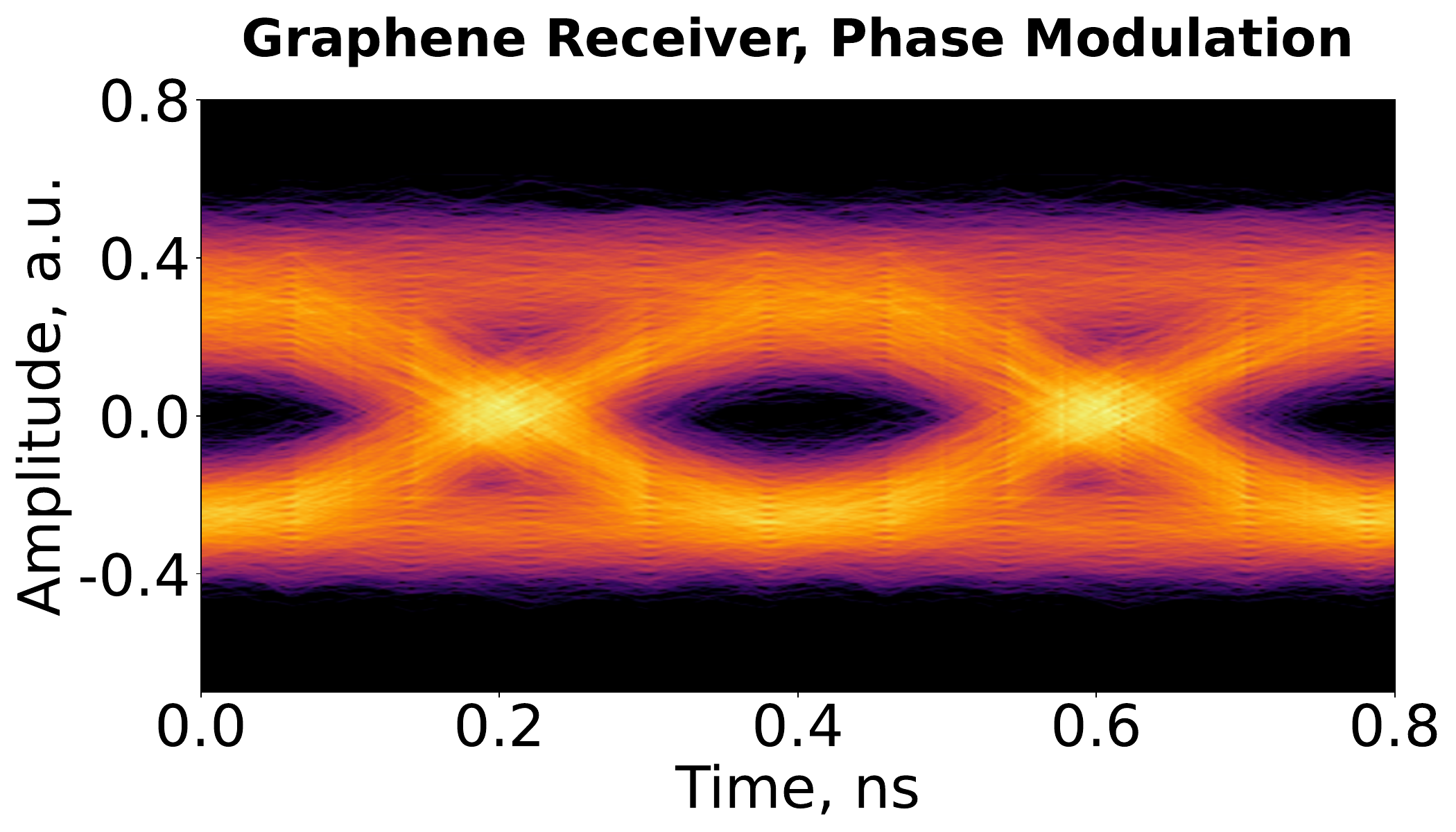}};
                \node[anchor=north west, font=\bfseries, fill=none, inner sep=2pt]
                at ([xshift=5pt,yshift=5pt]img4.north west) {\textbf{d}};
            \end{tikzpicture}
            \label{fig:EyeGD}
        \end{subfigure}
    \end{tabular}
    
    \caption{\textbf{Demodulation of amplitude and phase signals to NRZ using envelope and graphene receivers.} Eye diagrams obtained with the benchmark receiver for OOK amplitude demodulation \textbf{(a)} and DBPSK phase demodulation \textbf{(b)}, and with the proposed graphene receiver for OOK amplitude demodulation \textbf{(c)} and DBPSK phase demodulation \textbf{(d)}.}
    \label{fig:EyeDiagrams}
\end{figure}

We now exploit the phase sensitivity of our graphene receiver to enable a signal demodulation based on phase-sensitive detection, namely DBPSK. We report in Fig.~\ref{fig:EyeDiagrams} the obtained eye diagrams of the demodulated baseband signals, using \textit{i}) the proposed receiver based on the graphene detector and \textit{ii}) a benchmark receiver based on an envelope detector (see Suppl.~Info.~S4 for details). We test both amplitude and phase demodulation of the two receivers, with an on-off keying (OOK) modulation for the amplitude demodulation and a DBPSK modulation for the phase demodulation, respectively. As expected, the benchmark receiver can purely detect the OOK signal (see Fig.~\ref{fig:EyeDiagrams}\reb{a}). During the transmission of the DBPSK signal, however, a weak baseband response is observed. This signal can be attributed to residual amplitude modulation in the phase modulator~\cite{diehl2017control}, which introduces a parasitic amplitude component that is detected by the envelope-based receiver (Fig.~\ref{fig:EyeDiagrams}\reb{b}). In contrast, the proposed graphene receiver successfully demodulates both OOK and DBPSK signals, as shown in Figs.~\ref{fig:EyeDiagrams}\reb{c} and~\ref{fig:EyeDiagrams}\reb{d}, with clear eye diagrams for both demodulations. Therefore, we experimentally demonstrate that our graphene receiver can demodulate a DBPSK signal into a baseband NRZ signal without any LO. This achievement validates the proof of principle of the graphene receiver as a combined W-band demodulator and phase detector, thus enabling a compact detection system on a single chip while reducing the complexity of the receiver scheme. Moreover, the eye diagrams in Figs.~\ref{fig:EyeDiagrams}\reb{d} and~\ref{fig:EyeDiagrams}\reb{c} demonstrate the benefit of phase over amplitude modulation as we can see from the respective eye openings. \\

\subsection*{Benchmarking graphene receiver performances}

\begin{figure}[htbp]
 \centering
    \begin{subfigure}[b]{0.48\textwidth}
        \centering
        \begin{tikzpicture}
            \node[anchor=south west, inner sep=0] (img1)
            {\includegraphics[width=\linewidth]{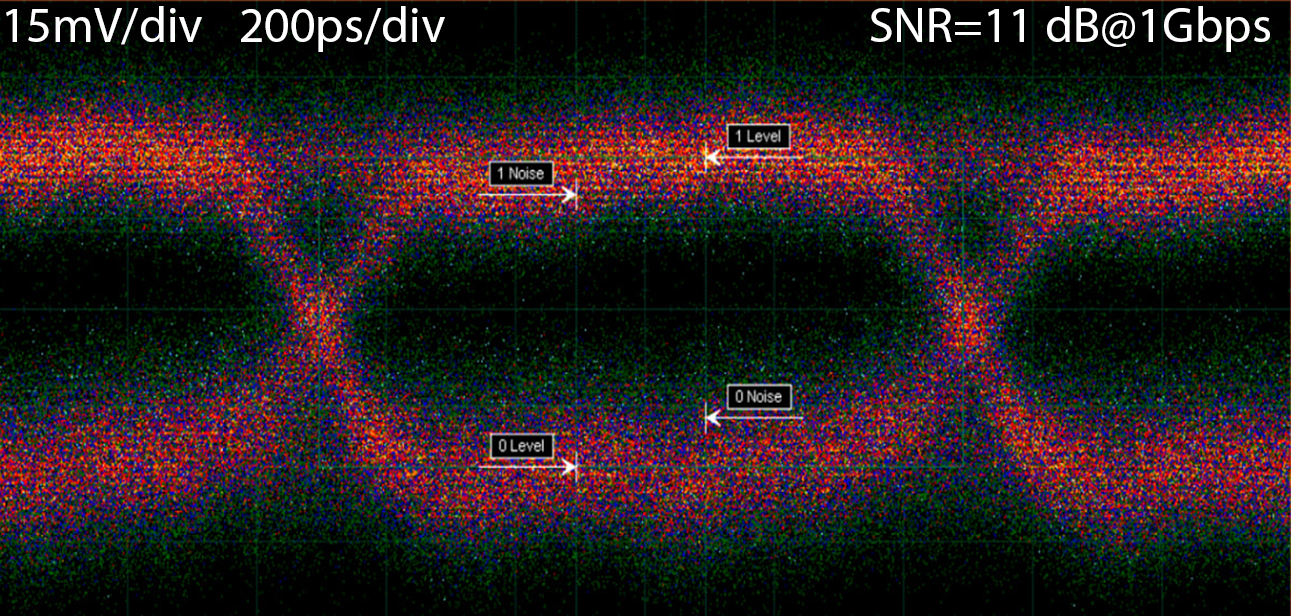}};
            \node[anchor=north west, font=\bfseries, fill=none, inner sep=2pt]
            at ([xshift=-5pt,yshift=10pt]img1.north west) {a};
        \end{tikzpicture}
        \label{fig:Eye1Gbps}
    \end{subfigure}
    \hfill
    \begin{subfigure}[b]{0.48\textwidth}
        \centering
        \begin{tikzpicture}
            \node[anchor=south west, inner sep=0] (img2)
            {\includegraphics[width=\linewidth]{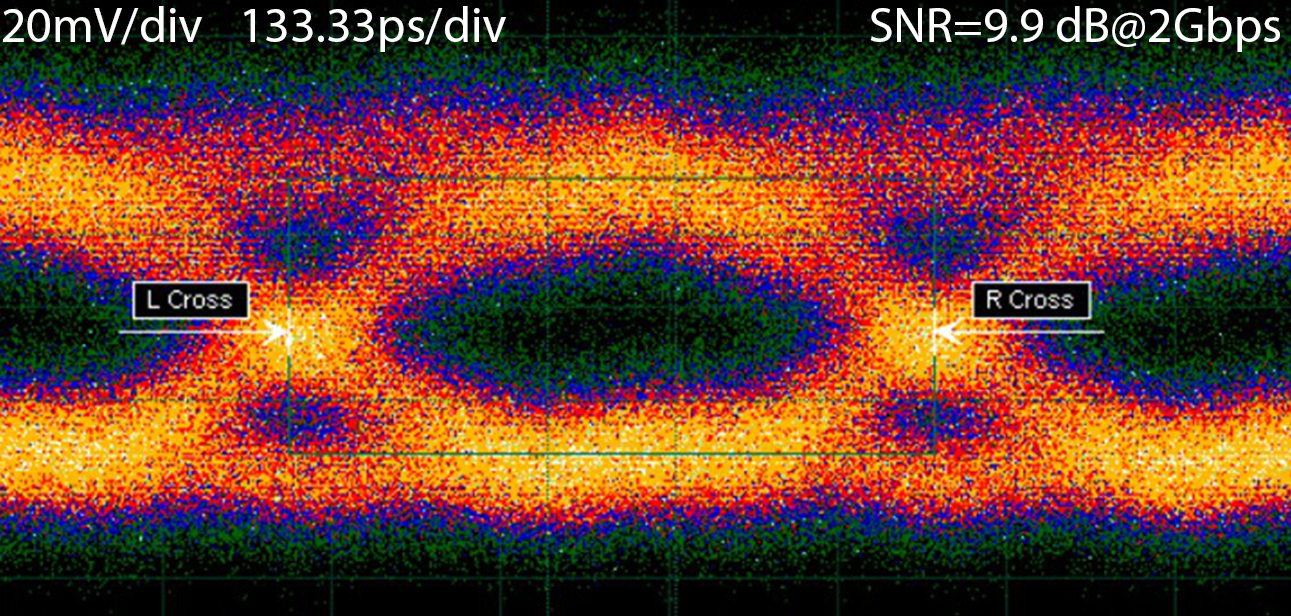}};
            \node[anchor=north west, font=\bfseries, fill=none, inner sep=2pt]
            at ([xshift=-5pt,yshift=10pt]img2.north west) {b};
        \end{tikzpicture}
        \label{fig:Eye2Gbps}
    \end{subfigure}

    \vspace{0.5cm} 
    \begin{subfigure}[b]{0.48\textwidth}
        \centering
        \begin{tikzpicture}
            \node[anchor=south west, inner sep=0] (img3)
            {\includegraphics[width=\linewidth]{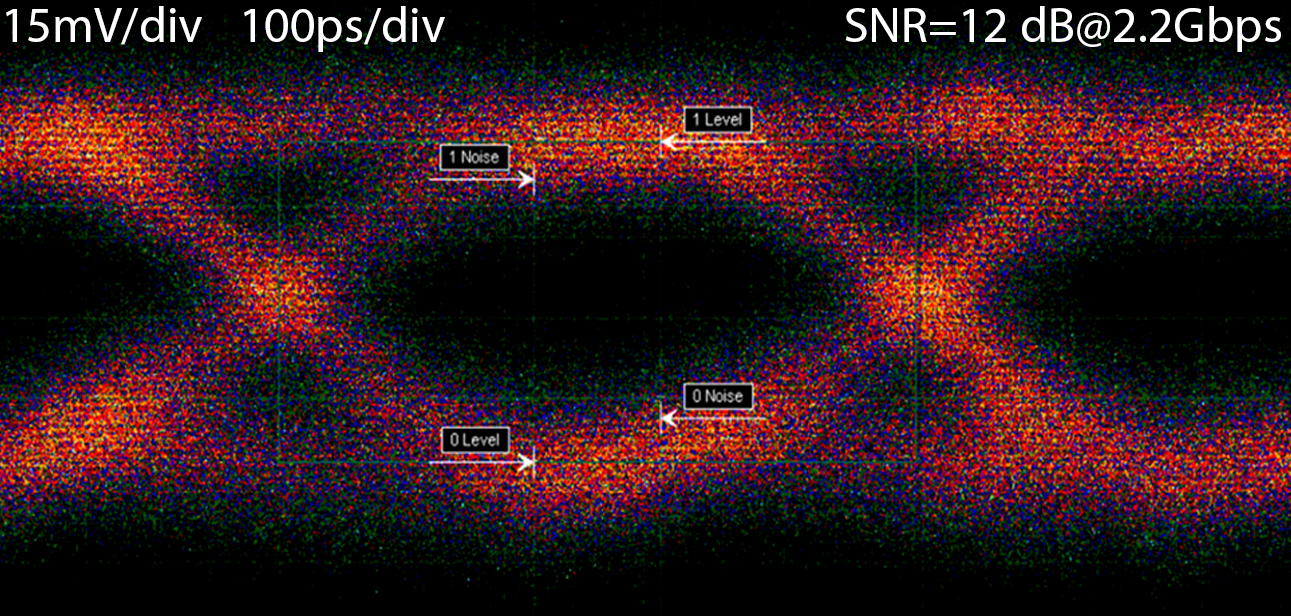}};
            \node[anchor=north west, font=\bfseries, fill=none, inner sep=2pt]
            at ([xshift=-5pt,yshift=10pt]img3.north west) {c};
        \end{tikzpicture}
        \label{fig:Eye2.2Gbps}
    \end{subfigure}
    \hfill
    \begin{subfigure}[b]{0.48\textwidth}
        \centering
        \begin{tikzpicture}
            \node[anchor=south west, inner sep=0] (img4)
            {\includegraphics[width=\linewidth]{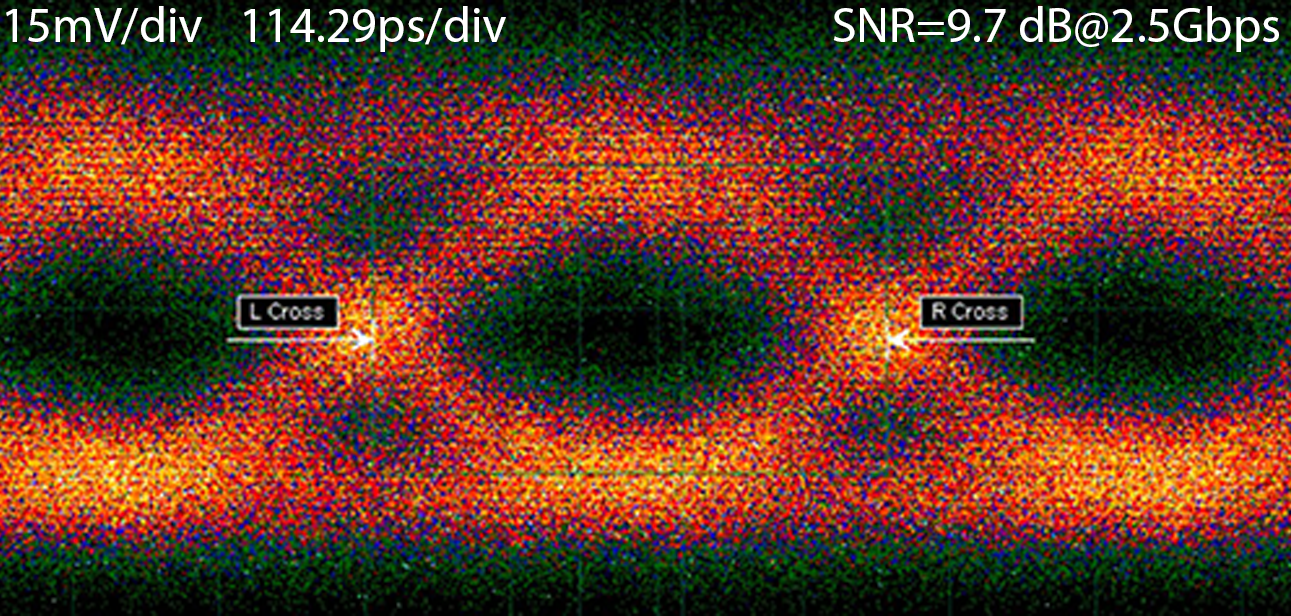}};
            \node[anchor=north west, font=\bfseries, fill=none, inner sep=2pt]
            at ([xshift=-5pt,yshift=10pt]img4.north west) {d};
        \end{tikzpicture}
        \label{fig:Eye2.5Gbps}
    \end{subfigure}

    \caption{\textbf{Real-time acquisition using DBPSK phase demodulation with the proposed graphene receiver.} Real-time eye diagrams measured for \textbf{(a)} 1 Gbps, \textbf{(b)} 2 Gbps, \textbf{(c)} 2.2 Gbps and \textbf{(d)} 2.5 Gbps bitrates, respectively.}
    \label{fig:EyeDiagramsAll}
\end{figure}

To show the compatibility of our proposed phase-sensitive graphene receiver with standard telecommunications requirements, such as the absence of signal post-processing, we now quantify real-time eye diagrams from DBPSK demodulations as shown in Fig.~\ref{fig:EyeDiagramsAll}. We observe clear (open) eye diagrams, directly from the real-time oscilloscope without any post-processing at 1, 2, 2.2 and 2.5 Gbps. We report data from the 2.5 Gbps measurements, as for higher values eye diagrams started showing significant distortion effects.\\

\begin{figure}[htbp]
 \centering

    \begin{subfigure}[b]{0.48\textwidth}
        \centering
        \begin{tikzpicture}
            \node[anchor=south west, inner sep=0] (img1)
            {\includegraphics[width=\linewidth]{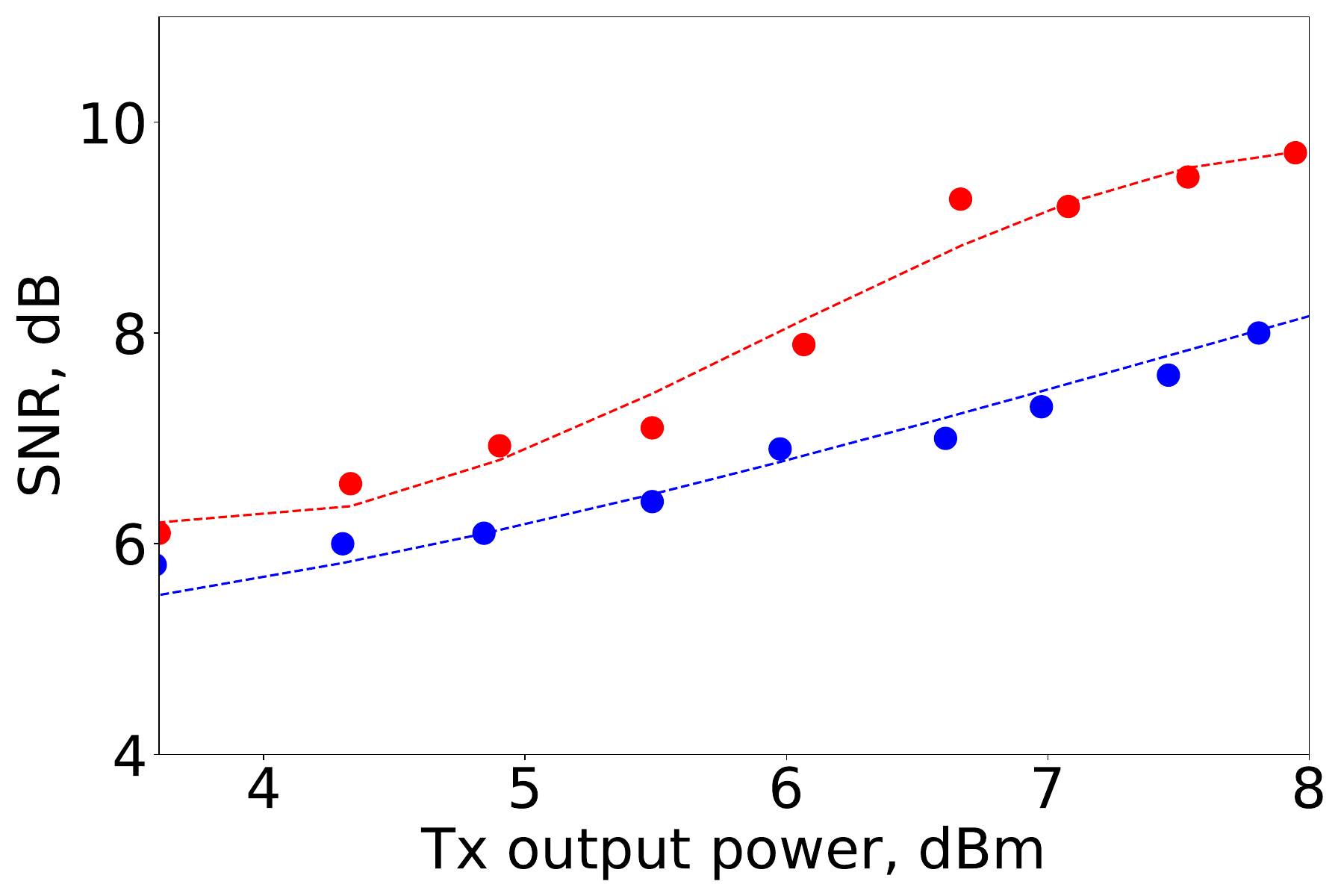}};
            \node[anchor=north west, font=\bfseries, fill=none, inner sep=2pt]
            at ([xshift=0pt,yshift=5pt]img1.north west) {a};
        \end{tikzpicture}
        \label{fig:SNR}
    \end{subfigure}
    \hfill
    \begin{subfigure}[b]{0.48\textwidth}
        \centering
        \begin{tikzpicture}
            \node[anchor=south west, inner sep=0] (img2)
            {\includegraphics[width=\linewidth]{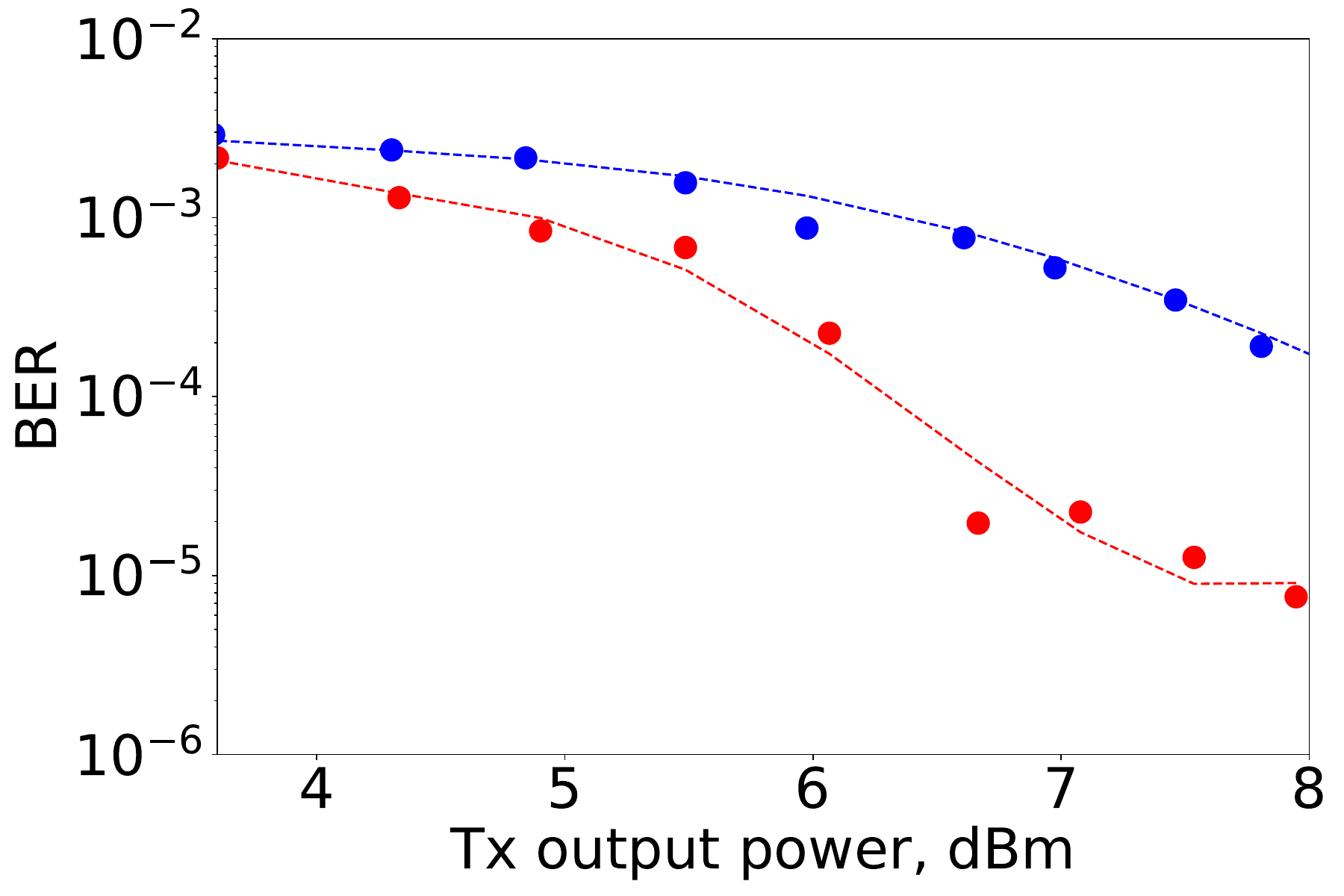}};
            \node[anchor=north west, font=\bfseries, fill=none, inner sep=2pt]
            at ([xshift=0pt,yshift=5pt]img2.north west) {b};
        \end{tikzpicture}
        \label{fig:BER}
    \end{subfigure}

    \caption{\textbf{Measured graphene receiver performances.} Signal to Noise  Ratio (SNR) \textbf{(a)} and Bit Error Rate (BER) \textbf{(b)} \textit{vs.} transmitter (Tx) output power for DBPSK and OOK modulation at a data rate of 2.5~Gbps. Red dots and curves demonstrate DBPSK phase demodulation, while blue dots and curves correspond to OOK amplitude demodulation. The BER curves are calculated from the measured SNR. The dotted curves guide to the eye.}
    \label{fig:BERandSNR}

\end{figure}

To quantify the performance of our graphene-based receiver, we measure the Signal-to-Noise Ratio (SNR) of DBPSK data transmission at 2.5 Gbps bitrate \textit{vs.} the transmitter output power at the antenna. We conduct the same experiment for OOK modulation at the same bitrate in order to demonstrate the difference of SNR at the same transmitter output power. These results are shown in Fig.~\ref{fig:BERandSNR}\reb{a}. The statistics are measured directly using the sampling oscilloscope and its built-in math function for real-time eye diagram analysis, while the transmitter output power is tuned by the variable optical attenuator (VOA) in front of the uni-traveling-carrier photodiode (UTC-PD). We calculate the bit error rate (BER) from the SNR measurements following the method proposed in Ref.~\cite{Proakis}. As shown in Fig.~\ref{fig:BERandSNR}\reb{b}, we report a BER below $10^{-3}$, which is a typical standard forward error correction threshold~\cite{ITU-T_G.975.1, ITU-R_F.758-6}, without any digital processing and in real-time. 

We observe that the BER curve for DBPSK modulation converges to an error floor approximately $5 \times 10^{-5}$ when the transmitter output power starting from approximately 6.5 dBm. Several factors may contribute to the appearance of this error floor. First, the PA on the receiver side has a $P_\text{1dB}$ of 13 dBm, while its estimated output power is about 10 dBm after the power amplifier on the receiver side, which is relatively close to the compression point. Second, although all measurements are conducted inside a Faraday cage, Suppl.~Info.~S4 provides an estimate of the background electromagnetic radiation from other devices in the setup, such as the pulse pattern generator (PPG), as well as from other electronic equipment in the laboratory. Third, the NFP antenna introduces additional losses, resulting in lower output power. Finally, two baseband amplifiers are used after the graphene detector to increase the signal level, which also introduces additional noise to the system.

\section*{Discussion}

Our experimental demonstration of a passive graphene-based homodyne receiver introduces a fundamentally new paradigm for coherent signal detection in high-frequency wireless systems. By exploiting the intrinsic interferometric properties of graphene integrated into a sub-THz cavity, we achieve simultaneous frequency downconversion and phase demodulation without the need for a local oscillator, biasing circuitry, or digital post-processing. Importantly, the graphene detector-interferometer constitutes the core demodulating element of the receiver, while the horn antenna, PA, and NFP antenna are employed to capture, amplify, and efficiently guide the signal to the sensitive area. In possible array-based implementations, a detector array combined with a focusing lens could potentially eliminate the need to use active elements \cite{soundarapandian_high-speed_2026}. This simplified receiver scheme represents a significant departure from conventional receiver designs, which are typically constrained by power-consuming components and complex signal processing. The ability to directly demodulate DBPSK signals in the W-band using a single passive graphene detector simplifies the receiver architecture and addresses key challenges in developing energy-efficient front-end modules for 6G networks. Our experimental results confirm successful OOK and DBPSK demodulations at data rates up to 2.5 Gbps, validating the feasibility of graphene-based receivers for compact, low-power millimeter-wave communication systems.\\

To go beyond our successful proof-of-concept, several practical implementations could further improve the system performance. A key limitation is the relatively low SNR, probably caused by losses at the output of the near-field probe antenna. Addressing this issue through improved antenna design or impedance matching would enable the replacement of the current power amplifier with a low-noise amplifier, thereby reducing noise and enhancing sensitivity. Additionally, integrating a millimeter-wave bandpass filter would suppress out-of-band noise, resulting in a cleaner baseband signal. These straightforward improvements are expected to significantly enhance the SNR, which is critical for supporting advanced modulation formats. While the current system demodulates DBPSK signals into NRZ format, improved SNR would enable higher-order schemes such as QPSK, offering greater spectral efficiency and high data throughput which are key requirements for future 6G wireless networks. The compatibility of the receiver with radio-over-fiber transmission is an important feature for its integration with classical optical fiber communication network infrastructure. This opens new opportunities for scalable, high-speed wireless data links in distributed antenna systems, edge computing nodes, and next-generation wireless access networks. The passive nature of the device further enhances its suitability for energy-constrained applications, including Internet of Things (IoT), wearable and mobile terminals. \\

In a longer term perspective, this work lays the foundation for a new class of graphene-based coherent receivers. Future research will focus on extending the receiver scheme to support higher-order modulation formats with higher baud rates, exploring higher frequency bands, improving responsivity and noise performance, and exploring further miniaturization through heterogeneous or monolithic circuit integration. These developments would enable fully passive, chip-scale transceivers capable of meeting the stringent demands of THz communications and future 6G infrastructure.


\backmatter
%

\subsection*{Methods} \label{Methods}

\textbf{Graphene-based detector design and fabrication.} The fabrication process begin with the assembly of hBN/graphene/hBN heterostructure on a 285\,nm thick SiO$_2$ layer grown on a high-resistivity silicon substrate (resistivity $>10~\text{k}\Omega .\text{cm}$, thickness 279\,$\mu$m, sourced from Siegert wafers) using a dry transfer process described in Ref.~\cite{purdie_cleaning_2018}. We next fabricate one-dimensional contacts~\cite{wang_one-dimensional_2013} on pristine regions determined by Raman spectroscopy (see Suppl. Info.~S1). The contacts are patterned using electron beam lithography (EBL) and followed by dry etching using SF$_6$ and O$_2$ as precursor gases to etch the hBN and graphene layers. We next evaporate a metal layer of Cr/Au by electron beam evaporation. A thin Cr (Ti) layer is used beneath the Au to promote adhesion, since noble metals bond weakly to dielectric surfaces \cite{Lazzari2020}. Finally, we pattern the antenna with arms 30\,$\mu$m wide and 340\,$\mu$m long, separated by a 300 nm gap, followed by a metal evaporation of Ti/Au by electron beam evaporation. \\

\textbf{W-band wireless transmitter.} To evaluate the performance of our proposed graphene-based receiver, we build a W-band transmitter, based on the concept of radio-over-fiber (RoF) fronthaul~\cite{blueSPACE2020}. 
The transmitter uses a single laser with a carrier frequency of 192.1 THz as shown in Fig.~\ref{fig:vertical}\reb{a}. A 41 GHz sinusoidal signal is used to generate two optical tones at $\pm$41 GHz around the laser frequency, after modulation in a Mach-Zehnder modulator (MZM) as shown in the spectrum in Suppl.~Info.~S5. The two optical tones are separated with a standard 50 GHz Dense Wavelength Division Multiplexing (DWDM) filter. We modulate the signal onto one of the two tones via an optical phase modulator (PM) using a pulse pattern generator (PPG) for a data transmission and a 10 Hz source triangle for a phase sensitive measurements. The peak-to-peak voltage of the driving signal is set to 2 V to achieve a $\pi/2$ optical phase shift, and for the 10 Hz source triangle signal with peak-to-peak voltage of 8 V. The two tones are then combined and amplified by an Erbium-Doped Fiber Amplifier (EDFA) and subsequently fed to a uni-traveling-carrier photodiode (UTC-PD) that generates a W-band signal at 82 GHz by optical photomixing~\cite{blueSPACE2020}. Polarization controllers are used, as shown in Fig.~\ref{fig:vertical}\reb{a} to align the polarization to achieve the best match in the PD. The level of the input optical power to the UTC-PD is controlled by a variable optical attenuator (VOA) set to achieve an input level of approximately -0.24 dBm yielding a photocurrent of 0.420-0.510 mA, which corresponds to an output power from -1.91 to -0.24 dBm.  Moreover, a polarizer is placed in front of the UTC-PD to prevent any undesirable amplitude modulation due to polarization variations.
After PD, a power amplifier (PA) and a horn antenna are used to transmit the signal into the air, as shown in Figure~\ref{fig:vertical}\reb{a}. The PA has a gain of 35 dB and a $P_\text{1dB}$ of 13 dBm. The horn antenna has a gain of 24 dBi and an aperture of 25.3 $\times$ 20.7 mm, which corresponds to a minimum distance of approximately 350 mm for the far-field condition at 82 GHz \cite{balanis2016antenna}. From the output power of the UTC-PD, we can estimate a total transmitter power of 28.5-33 dBm at the antenna.\\

\textbf{W-band wireless receiver.} On the receiver side, a corresponding horn antenna with 24 dBi gain and the same specifications as the transmitter antenna is used (as shown in Fig.~\ref{fig:vertical}\reb{b}). The transmitter and receiver antennas are separated by a distance of 760 mm to secure a far-field transmission condition as customary for a telecommunication link. As the graphene detector is not packaged, a lens or near-field probe (NFP) antenna is required to illuminate the integrated circuit. We use an NFP antenna with a gain of 6.5 dBi as shown in Fig.~\ref{fig:vertical}\reb{b}, as it provides a more precise and stable alignment solution compared to lenses. Moreover, data transmission with the same detector and a NFP antenna has already been proven at 300 GHz with amplitude modulation~\cite{soundarapandian_high-speed_2026}. We can assume that the detector performance would improve further with proper packaging with a lens or waveguide interface~\cite{lensTHz}. Before the probe and after the receiver antenna, we place a PA of 20 dB gain and $P_\text{1dB}$ of 13 dBm. In addition, an isolator is inserted between the PA and the NFP antenna to prevent reflections. A PA has been used instead of a low noise amplifier (LNA) to achieve more output power at the input of the NFP antenna. The estimated power at the receiver antenna is -35 dBm. Considering the gain of the PA, horn and NFP antennas, the losses of isolator and waveguide sections, we get approximately 14.5 dBm at the output of the NFP antenna. The graphene detector and the waveguide assembly are placed on independent translation stages to achieve the best alignment with the transmitter, as shown in Fig.~\ref{fig:vertical}\reb{c}. We neglect the path loss from the NFP antenna to the graphene detector because their distance is less than 1 mm. At the output of the graphene detector, two baseband amplifiers have been used to increase the peak-to-peak voltage of the demodulated NRZ format signal. Each amplifier has a bandwidth going from 50 MHz to 6 GHz, a gain of 20 dB, and a noise figure of 3.5 dB. A low-pass filter (LPF) with 2.35 GHz 3 dB cut-off frequency is used to reduce out-of-band noise. For signal integrity and analysis, we employ two oscilloscopes: a sampling oscilloscope with a bandwidth of 18 GHz dedicated to eye diagram measurements for signal integrity evaluation, and a real-time oscilloscope with a bandwidth of 35 GHz for signal recording.




\section*{Supplementary Information}

The Supplementary Information presents the details of the fabrication procedure and the electrical characterization of the graphene detector-interferometer, the effect of the transmitter phase on the detection, the detection spectrum of the graphene receiver,  the description of the benchmark receivers for the phase demodulation and the optical transmitter spectrum.

\section*{Acknowledgments}

The authors would like to thank all the staff of the nanofabrication laboratory (NFL) at ICFO for their valuable discussions and essential insights. 
The ICN2 is funded by the CERCA programme / Generalitat de Catalunya. The ICN2 is supported by the Severo Ochoa Centres of Excellence programme, Grant CEX2021-001214-S, funded by MCIU/AEI/10.13039.501100011033. K.-J.T. acknowledges funding from the European Union’s Horizon 2020 research and innovation program under Grant Agreement No. 101125457
(ERC CoG "EQUATE").
S.C., K.P.S. and F.H.L.K. acknowledge PDC2022-133844-I00, funded by MCIN/AEI/10.13039/501100011033 and by the “European Union NextGenerationEU/PRTR". S.C., K.P.S. and F.H.L.K acknowledge funding by the European Union (ERC, TERACOMM, 101113529). Views and opinions expressed are however those of the author(s) only and do not necessarily reflect those of the European Union or the European Research Council Executive Agency. Neither the European Union nor the granting authority can be held responsible for them.
A.S., B.C. and I.T.M. acknowledge the EuroTech PhD program and the EU-funded HORIZON-JU-IA projects HICONNECTS (GA 101097296) and SMARTY (GA 101140087).

\section*{Data availability statement}

The data that support the findings of this study are
available from the corresponding author(s) upon reasonable request.

\section*{Competing interests}

The authors declare no competing interests.

\section*{Author contributions}

K.J.T and B.C. conceived the project. A.S. built the experimental setup and conducted the measurements with initial assistance from R.dlB. B.C. guided and supported A.S. while working on the experimental setup. K.P.S. and S.C. designed and fabricated the device. A.S., R.dlB., K.P.S., E.R., S.C., K.-J.T. and B.C. discussed the results and wrote the manuscript with input from all the authors. K.W. and T.T. synthesized the hBN crystals. All authors participated in the scientific discussions and review of the manuscript.

\clearpage
\bibliography{main_biblio}

\end{document}